\documentclass[aps,pra,reprint,twocolumn,groupedaddress]{revtex4-2}
\usepackage[T1]{fontenc}
\usepackage{amsmath}
\usepackage{amssymb}
\usepackage{graphicx}
\usepackage{dcolumn}
\usepackage{bm}

\begin{document}

\title{Reviving Friedrich--Wintgen bound states in the continuum in vertically asymmetric photonic lattices through radiation-ratio matching}

\author{Sun-Goo Lee}
\email{sungooleee@gmail.com}
\affiliation{Department of Data Information and Physics, Kongju National University, Gongju, 32588, Republic of Korea}
\affiliation{Institute of Application and Fusion for Light, Kongju National University, Cheonan, 31080, Republic of Korea}

\author{Wook-Jae Lee}
\email{wookjaelee@kongju.ac.kr}
\affiliation{Department of Data Information and Physics, Kongju National University, Gongju, 32588, Republic of Korea}
\affiliation{Institute of Application and Fusion for Light, Kongju National University, Cheonan, 31080, Republic of Korea}
\date{\today}

\begin{abstract}
Friedrich--Wintgen bound states in the continuum (BICs) appear near avoided crossings of two guided modes in vertically symmetric photonic lattices, but these BICs turn into quasi-BICs when vertical mirror symmetry is broken. In this study, we use temporal coupled-mode theory to reveal the physical origin of the disappearance of Friedrich--Wintgen BICs and propose a method for reviving them in vertically asymmetric photonic lattices. The coupling between the two guided modes gives rise to two hybrid modes and redistributes the radiation loss between them. We show that the formation of Friedrich--Wintgen BICs requires maximum redistribution of the radiation loss and equal radiation ratios of the two guided modes at the same wave vector. Here, we define the radiation ratio of a guided mode as the ratio of the complex amplitudes of the waves it radiates into the cover and the substrate. We refer to the equality of the two radiation ratios as radiation-ratio matching. In vertically symmetric lattices, radiation-ratio matching is automatically satisfied at every wave vector. In vertically asymmetric lattices, however, the two radiation ratios generally differ, so that the BICs disappear and both hybrid modes radiate even when the redistribution is maximized. Full-wave simulations demonstrate that a uniform dielectric layer of a specific thickness placed on the asymmetric lattice achieves radiation-ratio matching and revives the BICs. We further show that radiation-ratio matching can be achieved by various other modifications of the vertical dielectric distribution. Our results identify radiation-ratio matching as an effective design strategy for realizing Friedrich--Wintgen BICs in substrate-supported photonic lattices.
\end{abstract}

\maketitle

\section{Introduction}

A uniform dielectric slab waveguide supports guided modes, which are confined by total internal reflection and do not couple to external plane waves. In a planar photonic lattice, however, the periodic modulation of the dielectric function couples the guided modes to external plane waves, giving rise to resonances in the reflection and transmission spectra \cite{Wang1990,FanJoannopoulos2002,Ko2018,Huang2007,ChangHasnain2012,Niraula2015,Yoon2015,SGLee2015}. Under certain conditions, the lattice supports a special type of Bloch mode, known as a bound state in the continuum (BIC), which lies within the radiation continuum yet is completely decoupled from the external plane waves and thus has an infinite radiative $Q$ factor \cite{Marinica2008,Plotnik2011,Hsu2016,Koshelev2019Review,MKang2023,Khaliq2026}. BICs and the associated high-$Q$ resonances have attracted considerable attention from a fundamental point of view \cite{Zhang2018,Doeleman2018,Kang2025Janus,Su2026} and have found widespread applications in photonics, including lasing \cite{Kodigala2017,MSHwang2021}, sensing \cite{Tittl2018,Yesilkoy2019}, and the enhancement of nonlinear optical processes \cite{Koshelev2019,Liu2019}. BICs in planar photonic lattices can be classified into three types according to the mechanism that suppresses the radiation, namely symmetry-protected, accidental, and Friedrich--Wintgen BICs. Symmetry-protected BICs appear at the $\Gamma$ point because of the symmetry mismatch between the Bloch mode and the external plane waves \cite{Koshelev2018,SGLee2019PRB,SGLee2019OE}, and accidental BICs appear at generic wave vectors where the radiation of a single guided mode vanishes through destructive interference \cite{Hsu2013,Yang2014,Hu2022}. Friedrich--Wintgen BICs, in contrast, arise from the coupling of two resonances that share the same radiation channels \cite{Friedrich1985}. In photonic lattices supporting multiple guided modes, two modes of the same transverse parity, such as the $\mathrm{TE}_{0}$ and $\mathrm{TE}_{2}$ modes, can hybridize near the crossing point of their uncoupled dispersion curves and form an avoided crossing \cite{SGLee2020}. Friedrich--Wintgen BICs appear near the avoided crossing when the waves radiated by the two guided-mode components of a hybrid mode cancel each other in both the cover and the substrate \cite{Bulgakov2018,Azzam2018,Kikkawa2019}.

Symmetry-protected BICs are fixed at the $\Gamma$ point by the in-plane symmetry of the lattice, whereas the positions of accidental and Friedrich--Wintgen BICs in momentum space can be tuned by varying the lattice parameters. Owing to their topological nature, these tunable BICs are robust against symmetry-preserving variations of the lattice parameters and move continuously along the dispersion curves \cite{BZhen2014}. Multiple BICs can therefore be merged to enhance the $Q$ factors of nearby Bloch modes \cite{JJin2019,Kang2021,Kang2022,SGLee2023,Zhang2023,Bulgakov2023,Le2024,SGLee2024RiP,Tian2026}. Unlike symmetry-protected BICs, which exist regardless of vertical mirror symmetry, accidental and Friedrich--Wintgen BICs have been studied mainly in vertically symmetric lattices. For practical applications, however, it is often necessary to realize tunable BICs in vertically asymmetric structures, in which the lattice is fabricated on a substrate whose dielectric constant differs from that of the cover \cite{Glowadzka2021,Schiattarella2024}. In such asymmetric structures, the radiation into the cover and that into the substrate no longer vanish simultaneously, and the tunable BICs generally turn into quasi-BICs with finite $Q$ factors. Nevertheless, recent studies have demonstrated that tunable BICs can be recovered in vertically asymmetric lattices by adding a homogeneous layer on top of the lattice \cite{Bai2025,SGLee2026Recovery} or by co-etching bilayer structures \cite{Huang2026,SGLee2026Coetch}. Despite these advances, it remains unclear why Friedrich--Wintgen BICs, which rely on the mutual cancellation of the waves radiated by two guided modes, disappear under vertical asymmetry.

In this study, we clarify why Friedrich--Wintgen BICs disappear under vertical asymmetry and demonstrate that the BICs can be revived in one-dimensional (1D) photonic lattices on a SiO$_2$ substrate with an air cover. By using temporal coupled-mode theory, we first analyze the avoided crossing between the $\mathrm{TE}_{0}$ and $\mathrm{TE}_{2}$ guided modes and show that their coupling redistributes the radiation loss between the two hybrid modes. We find that the formation of Friedrich--Wintgen BICs requires maximum redistribution of the radiation loss and equal radiation ratios of the two guided modes at the same wave vector. Here, we define the radiation ratio of a guided mode as the ratio of the complex amplitude of the wave it radiates into the cover to that of the wave it radiates into the substrate, and we refer to the equality of the two radiation ratios as radiation-ratio matching. In vertically symmetric lattices with a SiO$_2$ substrate and cover, radiation-ratio matching is automatically satisfied at every wave vector. Consequently, when the loss redistribution is maximized, one hybrid mode acquires the entire radiation loss and the other becomes a nonradiating BIC. When the cover is replaced with air, however, the two radiation ratios generally differ, and the BICs disappear. We derive an analytical expression for the decay rate of the resulting quasi-BICs in asymmetric lattices and find that the radiative $Q$ factors remain finite even when the redistribution is maximized. The analytical results are verified by rigorous full-wave simulations. We further show that a uniform dielectric layer of a specific thickness placed on the asymmetric lattice achieves radiation-ratio matching and revives the BICs. Radiation-ratio matching can also be achieved by various other modifications of the vertical dielectric distribution. Our results provide an effective design strategy for reviving Friedrich--Wintgen BICs in substrate-supported photonic lattices.

\begin{figure}[t]
\centering
\includegraphics[width=\columnwidth]{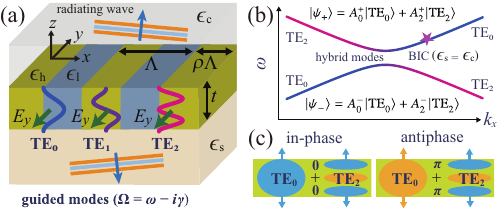}
\caption{\label{fig1} (a) Schematic of a 1D photonic lattice supporting multiple TE guided modes, which radiate into the cover and the substrate. (b) Conceptual illustration of the avoided crossing between the $\mathrm{TE}_{0}$ and $\mathrm{TE}_{2}$ modes. The colors of the band branches represent the principal components of the hybrid modes. (c) Interference of the waves radiated by the $\mathrm{TE}_{0}$ and $\mathrm{TE}_{2}$ components of the in-phase and antiphase hybrid modes. Blue and orange represent opposite signs of the electric field.}
\end{figure}

\section{Avoided crossings and formation of hybrid modes}

Figure~\ref{fig1}(a) illustrates the 1D photonic lattice used in this study to investigate Friedrich--Wintgen BICs with and without vertical mirror symmetry. The lattice layer of thickness $t$ is composed of high ($\epsilon_{\mathrm{h}}$) and low ($\epsilon_{\mathrm{l}}$) dielectric constant materials that alternate along the $x$ direction with the period $\Lambda$, where the width of the high dielectric constant region is $\rho\Lambda$. The cover and the substrate have the dielectric constants $\epsilon_{\mathrm{c}}$ and $\epsilon_{\mathrm{s}}$, respectively. Because the average dielectric constant $\epsilon_{\mathrm{avg}}=\epsilon_{\mathrm{l}}+\rho(\epsilon_{\mathrm{h}}-\epsilon_{\mathrm{l}})$ is larger than $\epsilon_{\mathrm{c}}$ and $\epsilon_{\mathrm{s}}$, the lattice layer acts as a slab waveguide, and a sufficiently thick layer supports multiple transverse electric guided modes $\mathrm{TE}_{0}$, $\mathrm{TE}_{1}$, and $\mathrm{TE}_{2}$, which are distinguished by the number of nodes of the electric field $E_y$ across the layer. Owing to the periodic modulation of the dielectric constant, the guided modes couple to the waves propagating in the cover and the substrate and become leaky modes that evolve in time as $\exp(-i\Omega t)$ with complex frequencies $\Omega=\omega-i\gamma$, where $\gamma$ is the radiative decay rate.

Figure~\ref{fig1}(b) schematically shows the photonic band structure near the avoided crossing between the $\mathrm{TE}_{0}$ and $\mathrm{TE}_{2}$ modes. The periodic modulation couples the two guided modes near the crossing point of the uncoupled dispersion curves, and the coupling opens a gap between the upper and lower band branches. The Bloch modes on the two band branches are hybrid modes $|\psi_{\pm}\rangle=A_{0}^{\pm}|\mathrm{TE}_{0}\rangle+A_{2}^{\pm}|\mathrm{TE}_{2}\rangle$, where $A_{0}^{\pm}$ and $A_{2}^{\pm}$ are the complex amplitudes of the $\mathrm{TE}_{0}$ and $\mathrm{TE}_{2}$ components on the upper ($+$) and lower ($-$) branches. Far from the avoided crossing, the hybrid mode on each band branch is dominated by a single guided mode, and the two branches interchange their principal components across the avoided crossing, as represented by the gradual change of colors in Fig.~\ref{fig1}(b). The radiation of a hybrid mode is determined by the interference of the waves radiated by its $\mathrm{TE}_{0}$ and $\mathrm{TE}_{2}$ components, as illustrated in Fig.~\ref{fig1}(c) for a lattice with symmetric cladding layers ($\epsilon_{\mathrm{c}}=\epsilon_{\mathrm{s}}$). Because the $\mathrm{TE}_{0}$ and $\mathrm{TE}_{2}$ modes are both even with respect to the mirror plane of the lattice layer, each mode radiates waves of the same amplitude and phase into the cover and the substrate, so that the phase difference between the waves radiated by the two components is the same on both sides of the lattice. When the two components are in phase, the radiated waves interfere constructively in the cover and in the substrate, and the hybrid mode is strongly leaky. When the two components are in antiphase with an appropriate amplitude ratio, the radiated waves cancel each other in the cover and in the substrate simultaneously, and the hybrid mode becomes a Friedrich--Wintgen BIC \cite{Hsu2016,SGLee2020}. The Friedrich--Wintgen BIC appears on one of the two band branches near the avoided crossing, as marked by the star in Fig.~\ref{fig1}(b).

\section{Temporal coupled-mode theory: formation and disappearance of BIC\lowercase{s}}

The formation of the Friedrich--Wintgen BICs illustrated in Fig.~\ref{fig1} can be understood from the temporal coupled-mode theory describing two resonances that radiate into the same ports \cite{WSuh2004}. We consider the leaky $\mathrm{TE}_{0}$ and $\mathrm{TE}_{2}$ modes with complex frequencies $\Omega_{0}=\omega_{0}-i\gamma_{0}$ and $\Omega_{2}=\omega_{2}-i\gamma_{2}$, respectively. In the absence of incident waves, the resonance amplitudes $\mathbf{A}=(A_{0}, A_{2})^{\mathrm{T}}$ evolve in time as $d\mathbf{A}/dt=-i\mathcal{H}\mathbf{A}$, where
\begin{equation}\label{Hamiltonian}
\mathcal{H} = \left ( \begin{matrix} \omega_{0} & \alpha  \\ \alpha  & \omega_{2} \\ \end{matrix} \right ) -i \left ( \begin{matrix} \gamma_{0} & \beta \\ \beta & \gamma_{2} \\ \end{matrix} \right ).
\end{equation}
Here, $\alpha$ denotes the near-field coupling between the two guided modes, and $\beta$ represents the far-field coupling through the interference of the radiated waves \cite{SGLee2020}. Both $\alpha$ and $\beta$ are real owing to time-reversal symmetry and the in-plane mirror symmetry of the lattice. The eigenmodes of $\mathcal{H}$ are the two hybrid modes $|\psi_{\pm}\rangle$, whose complex eigenfrequencies are given by
\begin{equation}\label{eigen}
\begin{split}
\Omega_{\pm}={}&\frac{\omega_{0}+\omega_{2}}{2}-i\frac{\gamma_{0}+\gamma_{2}}{2}\\
&\pm\frac{1}{2}\sqrt{(\Delta\omega-i\Delta\gamma)^2+4(\alpha-i\beta)^2},
\end{split}
\end{equation}
where $\Delta\omega=\omega_{0}-\omega_{2}$ and $\Delta\gamma=\gamma_{0}-\gamma_{2}$. As the wave vector $k_x$ is varied across the crossing point of the two uncoupled modes, $\Delta\omega$ changes sign, and the real parts of $\Omega_{\pm}$ trace the two branches of the avoided crossing.

The decay rates of the two hybrid modes, $-\mathrm{Im}(\Omega_{\pm})$, add up to $\gamma_{0}+\gamma_{2}$ at every $k_x$, as follows directly from Eq.~(\ref{eigen}). The coupling thus does not change the total radiation loss but redistributes it between the two hybrid modes. For a BIC to form, the decay rate of one hybrid mode must reach $\gamma_{0}+\gamma_{2}$, while that of the other must vanish. The extent of this redistribution is determined by the imaginary part of the square-root term in Eq.~(\ref{eigen}). For given $\gamma_{0}$, $\gamma_{2}$, and $\beta$, the difference between the two decay rates reaches its maximum when
\begin{equation}\label{FWcondition}
\frac{\Delta\gamma}{\Delta\omega}=\frac{\beta}{\alpha}.
\end{equation}
Equation~(\ref{FWcondition}) is the condition under which the two matrices in Eq.~(\ref{Hamiltonian}) commute. The hybrid modes then coincide with the eigenmodes of the second matrix in Eq.~(\ref{Hamiltonian}), and because the decay rate of a hybrid mode must lie between the two eigenvalues of the second matrix, the difference between the two decay rates is the largest. Under this condition, Eq.~(\ref{eigen}) yields the decay rates of the two hybrid modes as
\begin{equation}\label{rates}
\gamma=\frac{\gamma_{0}+\gamma_{2}}{2}\pm\frac{1}{2}\sqrt{\Delta\gamma^2+4\beta^2}.
\end{equation}
Because a decay rate cannot be negative, Eq.~(\ref{rates}) requires $\beta^2\leq\gamma_{0}\gamma_{2}$, and the smaller decay rate vanishes when the far-field coupling reaches its maximum, $\beta^2=\gamma_{0}\gamma_{2}$. At the maximum far-field coupling, the waves radiated by the $\mathrm{TE}_{0}$ and $\mathrm{TE}_{2}$ modes interfere completely and can cancel each other in both the cover and the substrate. In the symmetric lattice, each of the $\mathrm{TE}_{0}$ and $\mathrm{TE}_{2}$ modes radiates waves of equal amplitude and phase into the cover and the substrate, and the far-field coupling reaches the maximum \cite{WSuh2004}. Consequently, the square root in Eq.~(\ref{rates}) equals $\gamma_{0}+\gamma_{2}$, and the two decay rates reduce to $\gamma_{0}+\gamma_{2}$ and zero. Equation~(\ref{FWcondition}) is satisfied at a wave vector $k_x=k_{\mathrm{BIC}}$ near the crossing point \cite{SGLee2020}. At $k_{\mathrm{BIC}}$, the waves radiated by the $\mathrm{TE}_{0}$ and $\mathrm{TE}_{2}$ components interfere constructively in the in-phase mode and destructively in the antiphase mode. The in-phase mode thus radiates with a decay rate of $\gamma_{0}+\gamma_{2}$, whereas the antiphase mode radiates into neither the cover nor the substrate and becomes the Friedrich--Wintgen BIC shown in Fig.~\ref{fig1}(b).

In photonic lattices with asymmetric cladding layers, the $\mathrm{TE}_{0}$ and $\mathrm{TE}_{2}$ modes no longer radiate waves of equal amplitude and phase into the cover and the substrate, and the maximum far-field coupling is not guaranteed. To find when the far-field coupling reaches the maximum, we treat the two ports separately. In the frequency and wave-vector ranges considered here, only the zeroth diffraction order propagates in the cover and the substrate. The outgoing waves in the cover and the substrate are given by $|s_{-}\rangle=\mathcal{D}\mathbf{A}$, where
\begin{equation}\label{Dmatrix}
\mathcal{D} = \left ( \begin{matrix} d_{0\mathrm{c}} & d_{2\mathrm{c}}  \\ d_{0\mathrm{s}}  & d_{2\mathrm{s}} \\ \end{matrix} \right )
\end{equation}
and $d_{0j}$ ($d_{2j}$) is the radiative coupling coefficient of the $\mathrm{TE}_{0}$ ($\mathrm{TE}_{2}$) mode to the cover ($j=\mathrm{c}$) or the substrate ($j=\mathrm{s}$). Energy conservation requires $\mathcal{D}^{\dagger}\mathcal{D}=2\Gamma$, where $\Gamma$ is the decay matrix in the second term of Eq.~(\ref{Hamiltonian}) \cite{WSuh2004}, so that $\gamma_{0}=(|d_{0\mathrm{c}}|^2+|d_{0\mathrm{s}}|^2)/2$, $\gamma_{2}=(|d_{2\mathrm{c}}|^2+|d_{2\mathrm{s}}|^2)/2$, and $\beta=(d_{0\mathrm{c}}^{*}d_{2\mathrm{c}}+d_{0\mathrm{s}}^{*}d_{2\mathrm{s}})/2$. Whether the far-field coupling reaches the maximum depends on how the radiation of each guided mode is distributed between the cover and the substrate. To quantify this distribution, we define the radiation ratio of a guided mode as the ratio of the complex amplitude of the wave it radiates into the cover to that of the wave it radiates into the substrate, which gives $\kappa_{0}=d_{0\mathrm{c}}/d_{0\mathrm{s}}$ for the $\mathrm{TE}_{0}$ mode and $\kappa_{2}=d_{2\mathrm{c}}/d_{2\mathrm{s}}$ for the $\mathrm{TE}_{2}$ mode. The radiation ratio is a complex quantity whose magnitude and phase give the amplitude ratio and the relative phase of the waves radiated by a single mode into the cover and the substrate. In terms of the radiation ratios, the condition for the maximum far-field coupling, $\beta^2=\gamma_{0}\gamma_{2}$, is written as
\begin{equation}\label{matching}
\kappa_{0}=\kappa_{2}.
\end{equation}
Under the condition in Eq.~(\ref{matching}), which we refer to as radiation-ratio matching, the waves radiated by the $\mathrm{TE}_{0}$ and $\mathrm{TE}_{2}$ components can cancel each other in the cover and the substrate simultaneously. The Friedrich--Wintgen BICs thus require two conditions, Eqs.~(\ref{FWcondition}) and (\ref{matching}), to be satisfied at the same wave vector.

In the symmetric lattice, the even transverse parity of both guided modes ensures that $\kappa_{0}=\kappa_{2}=1$ at every $k_x$, which is the origin of the maximum far-field coupling in the symmetric lattice. Radiation-ratio matching is therefore fulfilled automatically, and Eq.~(\ref{FWcondition}) alone determines where the BICs form. In asymmetric lattices, $\kappa_{0}$ and $\kappa_{2}$ vary with $k_x$ and differ from each other in general. The redistribution of the radiation loss is then incomplete even when Eq.~(\ref{FWcondition}) is satisfied. The expressions for $\gamma_{0}$, $\gamma_{2}$, and $\beta$ give $\gamma_{0}\gamma_{2}-\beta^2=\gamma_{0\mathrm{s}}\gamma_{2\mathrm{s}}|\kappa_{0}-\kappa_{2}|^2$, where $\gamma_{0\mathrm{s}}=|d_{0\mathrm{s}}|^2/2$ and $\gamma_{2\mathrm{s}}=|d_{2\mathrm{s}}|^2/2$ are the partial decay rates of the two modes into the substrate, and the decay rate of the antiphase mode, the smaller one in Eq.~(\ref{rates}), becomes
\begin{equation}\label{gammab}
\gamma_{\mathrm{a}}=\frac{\gamma_{0}+\gamma_{2}}{2}-\frac{1}{2}\sqrt{(\gamma_{0}+\gamma_{2})^2-4\gamma_{0\mathrm{s}}\gamma_{2\mathrm{s}}\left | \kappa_{0}-\kappa_{2} \right |^2},
\end{equation}
which for a small mismatch reduces to $\gamma_{\mathrm{a}}\approx\gamma_{0\mathrm{s}}\gamma_{2\mathrm{s}}|\kappa_{0}-\kappa_{2}|^2/(\gamma_{0}+\gamma_{2})$. The Friedrich--Wintgen BICs are consequently replaced by quasi-BICs whose $Q$ factors scale as $|\kappa_{0}-\kappa_{2}|^{-2}$ for small mismatches.

\begin{figure}[t!]
\centering
\includegraphics[width=\columnwidth]{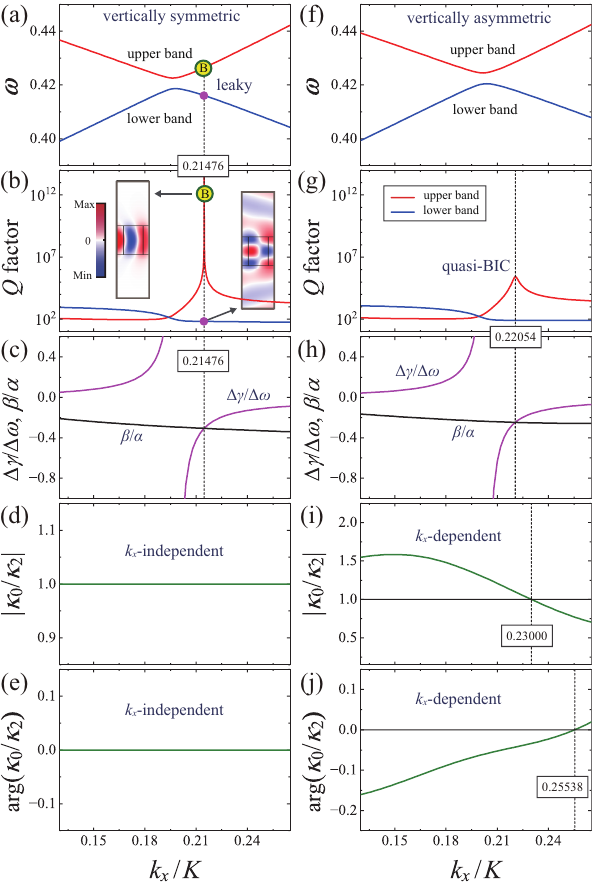}
\caption{\label{fig2} FEM-simulated (a), (f) dispersion relations and (b), (g) radiative $Q$ factors near the avoided crossing of the $\mathrm{TE}_{0}$ and $\mathrm{TE}_{2}$ modes in lattices with (a)--(e) symmetric ($\epsilon_{\mathrm{c}}=\epsilon_{\mathrm{s}}=2.1316$) and (f)--(j) asymmetric ($\epsilon_{\mathrm{c}}=1$, $\epsilon_{\mathrm{s}}=2.1316$) cladding layers. The two sides of Eq.~(\ref{FWcondition}) in (c) and (h) and the magnitude ratios and phase differences of the radiation ratios $\kappa_{0}$ and $\kappa_{2}$ in (d), (e), (i), and (j) were evaluated from the simulated hybrid modes. The yellow markers labeled B in (a) and (b) denote the Friedrich--Wintgen BICs. The insets in (b) show the electric field ($E_y$) distributions of the BIC and the leaky mode on the lower band at the same wave vector. The vertical dotted lines in (a)--(c), (g), and (h) indicate the wave vectors at which Eq.~(\ref{FWcondition}) is satisfied. The vertical dotted lines in (i) and (j) indicate the wave vectors at which $|\kappa_{0}/\kappa_{2}|=1$ and $\arg(\kappa_{0}/\kappa_{2})=0$, respectively. The phase difference $\arg(\kappa_{0}/\kappa_{2})$ in (e) and (j) is given in units of $\pi$. The lattice parameters are $\epsilon_{\mathrm{h}}=11.0$, $\epsilon_{\mathrm{l}}=6.0$, $\rho=0.60$, and $t=1.2\Lambda$.}
\end{figure}

The formation and disappearance of the Friedrich--Wintgen BICs described above are confirmed by finite-element method (FEM) simulations for lattices on a SiO$_2$ substrate ($\epsilon_{\mathrm{s}}=2.1316$) with $\epsilon_{\mathrm{h}}=11.0$, $\epsilon_{\mathrm{l}}=6.0$, $\rho=0.60$, and $t=1.2\Lambda$. Figures~\ref{fig2}(a)--\ref{fig2}(e) show the results for the symmetric lattice with $\epsilon_{\mathrm{c}}=\epsilon_{\mathrm{s}}$. In Fig.~\ref{fig2}(a), the dispersion curves of the $\mathrm{TE}_{0}$ and $\mathrm{TE}_{2}$ modes form an avoided crossing with upper and lower bands, where the frequency $\omega$ is given in units of $2\pi c/\Lambda$ and $K=2\pi/\Lambda$ is the magnitude of the grating vector. Figure~\ref{fig2}(b) shows that the $Q$ factor of the upper band diverges at $k_{\mathrm{BIC}}/K=0.21476$, whereas the lower band remains leaky with $Q\approx 66$ at the same wave vector. As shown in the insets of Fig.~\ref{fig2}(b), the electric field of the upper-band mode at $k_{\mathrm{BIC}}$ is well confined to the lattice layer, while the lower-band mode radiates into the cover and the substrate. The two conditions for the Friedrich--Wintgen BICs, Eqs.~(\ref{FWcondition}) and (\ref{matching}), are examined in Figs.~\ref{fig2}(c)--\ref{fig2}(e). For this purpose, the $\mathrm{TE}_{0}$ and $\mathrm{TE}_{2}$ components, which propagate in the $+x$ and $-x$ directions, respectively, were obtained as linear combinations of the simulated hybrid modes on the upper and lower bands. The elements of $\mathcal{H}$ and $\mathcal{D}$ were determined from the complex eigenfrequencies of the hybrid modes and the amplitudes of the waves radiated into the cover and the substrate, with $\mathcal{H}$ kept symmetric and $\mathcal{D}^{\dagger}\mathcal{D}=2\Gamma$ imposed. In Fig.~\ref{fig2}(c), which shows the two sides of Eq.~(\ref{FWcondition}), the ratio $\Delta\gamma/\Delta\omega$ diverges at the crossing point of the two uncoupled modes, where $\Delta\omega$ changes sign, whereas $\beta/\alpha$ varies slowly with $k_x$, and the two curves intersect at $k_{\mathrm{BIC}}$. Figures~\ref{fig2}(d) and \ref{fig2}(e) show that the magnitude ratio $|\kappa_{0}/\kappa_{2}|$ of the two radiation ratios is unity and the phase difference $\arg(\kappa_{0}/\kappa_{2})$ is zero at every $k_x$, as expected from $\kappa_{0}=\kappa_{2}=1$ in the symmetric lattice. Equations~(\ref{FWcondition}) and (\ref{matching}) are thus satisfied simultaneously at $k_{\mathrm{BIC}}$, where the $Q$ factor of the upper band diverges. In the FEM simulations, the eigenmodes and the associated radiative properties were calculated in a computational domain of size $\Lambda\times13\Lambda$ using eigenfrequency analysis in COMSOL Multiphysics with Floquet periodic boundary conditions along the $x$ direction and perfectly matched layers along the $z$ direction.

Figures~\ref{fig2}(f)--\ref{fig2}(j) show the corresponding results for the asymmetric lattice with an air cover ($\epsilon_{\mathrm{c}}=1$). The avoided crossing in Fig.~\ref{fig2}(f) is similar to that in the symmetric lattice, but the $Q$ factor of the upper band in Fig.~\ref{fig2}(g) no longer diverges and has a maximum of $2.6\times10^{5}$ at $k_x/K=0.22066$, indicating that the BICs are replaced by quasi-BICs. Figure~\ref{fig2}(h) shows that $\Delta\gamma/\Delta\omega$ and $\beta/\alpha$ intersect at $k_x/K=0.22054$, close to the maximum of the $Q$ factor, so that Eq.~(\ref{FWcondition}) is satisfied in the asymmetric lattice as well. Figures~\ref{fig2}(i) and \ref{fig2}(j) show that $\kappa_{0}$ and $\kappa_{2}$ differ from each other and vary with $k_x$. At $k_x/K=0.22054$, the magnitude ratio is 1.10 and the phase difference is $-0.043\pi$. The magnitude ratio reaches unity at $k_x/K=0.23000$, where the phase difference is $-0.034\pi$, and the phase difference vanishes at $k_x/K=0.25538$, where the magnitude ratio is 0.77. Because the magnitudes and the phases of the two radiation ratios are matched at different wave vectors, $\kappa_{0}=\kappa_{2}$ is not satisfied at any $k_x$ in the simulated range, and the $Q$ factor remains finite, in accordance with Eq.~(\ref{gammab}).

\section{Reviving Friedrich--Wintgen BIC\lowercase{s} by radiation-ratio matching}

In vertically symmetric lattices, the Friedrich--Wintgen BICs are generally found in momentum space near avoided crossings. Equation~(\ref{rates}) shows that the BICs form when Eq.~(\ref{FWcondition}) is satisfied and the far-field coupling is at its maximum, $\kappa_{0}=\kappa_{2}$ ($\beta^2=\gamma_{0}\gamma_{2}$). Vertical mirror symmetry automatically ensures $\kappa_{0}=\kappa_{2}=1$ at every $k_x$, so that the BICs are readily found at the wave vector where Eq.~(\ref{FWcondition}) is satisfied. In vertically asymmetric lattices, in contrast, $\kappa_{0}=\kappa_{2}$ is not satisfied in general, and the BICs disappear. Importantly, Eqs.~(\ref{rates}) and (\ref{matching}) show that the BICs require $\kappa_{0}=\kappa_{2}$ rather than $\kappa_{0}=\kappa_{2}=1$. In other words, vertical mirror symmetry is not required, and the Friedrich--Wintgen BICs can form when $\kappa_{0}=\kappa_{2}$ is achieved at the wave vector where Eq.~(\ref{FWcondition}) is satisfied. In this study, to revive the Friedrich--Wintgen BICs in the asymmetric lattice by radiation-ratio matching, we introduce a radiation-ratio matching layer (RML), a uniform dielectric layer of thickness $h$ and dielectric constant $\epsilon_{\mathrm{m}}$ placed between the lattice layer and the air cover. Because the RML modifies the effective boundary condition at the upper surface of the lattice layer, the waves radiated by each guided mode into the cover and the substrate both change with the RML thickness, so that $\kappa_{0}$ and $\kappa_{2}$ can be tuned while the lattice layer and the substrate remain unchanged.

\begin{figure}[t]
\centering
\includegraphics[width=\columnwidth]{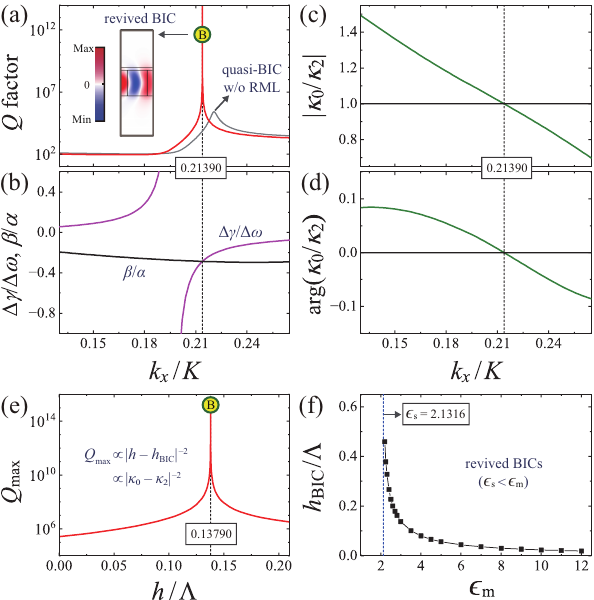}
\caption{\label{fig3} FEM-simulated (a) radiative $Q$ factors of the upper band, (b) two sides of Eq.~(\ref{FWcondition}), and (c) magnitude ratio and (d) phase difference of the radiation ratios $\kappa_{0}$ and $\kappa_{2}$ in the asymmetric lattice ($\epsilon_{\mathrm{c}}=1$, $\epsilon_{\mathrm{s}}=2.1316$) with an RML of $\epsilon_{\mathrm{m}}=3.0$ and $h=0.13790\Lambda$. The inset in (a) shows the $E_y$ distribution of the revived BIC. The vertical dotted lines in (a)--(d) indicate the wave vector at which Eq.~(\ref{FWcondition}) is satisfied. The phase difference $\arg(\kappa_{0}/\kappa_{2})$ in (d) is given in units of $\pi$. (e) Maximum $Q$ factor of the upper band $Q_{\mathrm{max}}$ as a function of the RML thickness $h$ for $\epsilon_{\mathrm{m}}=3.0$. (f) RML thickness $h_{\mathrm{BIC}}$ at which the BICs are revived as a function of $\epsilon_{\mathrm{m}}$. The yellow markers labeled B in (a) and (e) denote the revived BICs. The lattice parameters are $\epsilon_{\mathrm{h}}=11.0$, $\epsilon_{\mathrm{l}}=6.0$, $\rho=0.60$, and $t=1.2\Lambda$.}
\end{figure}

We now show that the Friedrich--Wintgen BICs can be revived in substrate-supported photonic lattices with an air cover despite the absence of vertical mirror symmetry. Figures~\ref{fig3}(a)--\ref{fig3}(d) show the FEM-simulated results for the asymmetric lattice in Figs.~\ref{fig2}(f)--\ref{fig2}(j) with an RML of $\epsilon_{\mathrm{m}}=3.0$ and $h=0.13790\Lambda$. As shown in Fig.~\ref{fig3}(a), the $Q$ factor of the upper band without the RML has a finite maximum of $2.6\times10^{5}$, whereas the $Q$ factor with the RML diverges at $k_x/K=0.21390$. The inset of Fig.~\ref{fig3}(a) shows that the electric field of the upper-band mode at this wave vector is well confined to the lattice layer and the RML. The Friedrich--Wintgen BICs are thus revived, and the RML thickness at which the BICs are revived is hereafter denoted by $h_{\mathrm{BIC}}$. Figures~\ref{fig3}(b)--\ref{fig3}(d) show why the BICs are revived at this thickness. Equation~(\ref{FWcondition}) is satisfied at $k_x/K=0.21390$, where $\Delta\gamma/\Delta\omega$ and $\beta/\alpha$ intersect in Fig.~\ref{fig3}(b). Without the RML, as shown in Figs.~\ref{fig2}(i) and \ref{fig2}(j), the magnitude ratio $|\kappa_{0}/\kappa_{2}|$ and the phase difference $\arg(\kappa_{0}/\kappa_{2})$ at the wave vector satisfying Eq.~(\ref{FWcondition}) are 1.10 and $-0.043\pi$, respectively. Because of the mismatch between the two radiation ratios, $\gamma_{\mathrm{a}}$ in Eq.~(\ref{gammab}) remains finite, and the Friedrich--Wintgen BICs disappear. With the RML, by contrast, the magnitude ratio in Fig.~\ref{fig3}(c) is unity and the phase difference in Fig.~\ref{fig3}(d) is zero at the wave vector satisfying Eq.~(\ref{FWcondition}). The two radiation ratios are therefore matched, so that $\gamma_{\mathrm{a}}$ in Eq.~(\ref{gammab}) vanishes and the Friedrich--Wintgen BICs are revived.

When $h$ deviates from $h_{\mathrm{BIC}}$, the two radiation ratios are no longer matched, and the revived BICs turn into quasi-BICs with finite $Q$ factors. Figure~\ref{fig3}(e) shows the maximum $Q$ factor of the upper band, $Q_{\mathrm{max}}$, as a function of $h$ for $\epsilon_{\mathrm{m}}=3.0$. As $h$ increases, $Q_{\mathrm{max}}$ increases from $2.6\times10^{5}$ at $h=0$, diverges at $h=h_{\mathrm{BIC}}$, and decreases with a further increase in $h$. Near $h_{\mathrm{BIC}}$, the mismatch $|\kappa_{0}-\kappa_{2}|$ at the wave vector of $Q_{\mathrm{max}}$ is proportional to $|h-h_{\mathrm{BIC}}|$, so that $Q_{\mathrm{max}}$ scales as $|h-h_{\mathrm{BIC}}|^{-2}$, in accordance with the $|\kappa_{0}-\kappa_{2}|^{-2}$ dependence predicted by Eq.~(\ref{gammab}). A high $Q$ factor is maintained over a finite range of RML thicknesses around $h_{\mathrm{BIC}}$, with $Q_{\mathrm{max}}$ remaining higher than $10^{7}$ for $0.11\Lambda\leq h\leq 0.17\Lambda$. The thickness $h_{\mathrm{BIC}}$ depends on the dielectric constant of the RML. As shown in Fig.~\ref{fig3}(f), the Friedrich--Wintgen BICs are revived for every $\epsilon_{\mathrm{m}}$ examined from 2.2 to 12, and $h_{\mathrm{BIC}}$ decreases from $0.45909\Lambda$ to $0.01898\Lambda$ as $\epsilon_{\mathrm{m}}$ increases. The revived BICs in Fig.~\ref{fig3}(f) are all found for $\epsilon_{\mathrm{m}}>\epsilon_{\mathrm{s}}$, and $h_{\mathrm{BIC}}$ increases steeply as $\epsilon_{\mathrm{m}}$ approaches $\epsilon_{\mathrm{s}}$ from above. With the air cover, the electric fields of the eigenmodes are shifted toward the substrate because $\epsilon_{\mathrm{c}}<\epsilon_{\mathrm{s}}$. Owing to the different degrees of confinement of the $\mathrm{TE}_{0}$ and $\mathrm{TE}_{2}$ modes, the shift changes $\kappa_{0}$ and $\kappa_{2}$ by different amounts, resulting in a mismatch between the two radiation ratios. An RML with $\epsilon_{\mathrm{m}}>\epsilon_{\mathrm{s}}$ shifts the electric fields back toward the cover. As $h$ increases, $\kappa_{0}$ and $\kappa_{2}$ vary at different rates and coincide at $h=h_{\mathrm{BIC}}$. As the difference between $\epsilon_{\mathrm{m}}$ and $\epsilon_{\mathrm{s}}$ decreases, the RML shifts the electric fields less effectively, and a thicker RML is required to match the two radiation ratios. For $\epsilon_{\mathrm{m}}=\epsilon_{\mathrm{s}}$, the lattice with the RML becomes the vertically symmetric lattice supporting the Friedrich--Wintgen BICs in the limit of infinite $h$. For $\epsilon_{\mathrm{m}}<\epsilon_{\mathrm{s}}$, the dielectric constant above the lattice layer remains lower than $\epsilon_{\mathrm{s}}$ regardless of the RML thickness, and no revived BIC is found in our FEM simulations.

\begin{figure}[t!]
\centering
\includegraphics[width=\columnwidth]{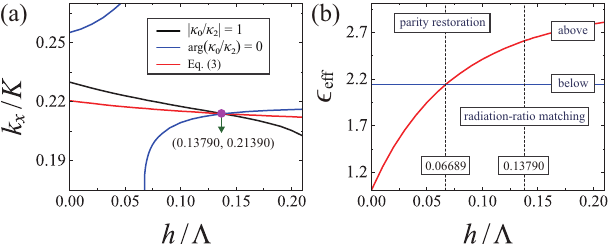}
\caption{\label{fig4} (a) Wave vectors satisfying $|\kappa_{0}/\kappa_{2}|=1$, $\arg(\kappa_{0}/\kappa_{2})=0$, and Eq.~(\ref{FWcondition}) and (b) effective dielectric constants $\epsilon_{\mathrm{eff}}$ of the media above and below the lattice layer as functions of the RML thickness $h$ for $\epsilon_{\mathrm{m}}=3.0$. The wave vectors in (a) were evaluated from the FEM-simulated hybrid modes. The effective dielectric constants in (b) were evaluated for the upper-band mode at the wave vector of $Q_{\mathrm{max}}$. The lattice parameters are $\epsilon_{\mathrm{h}}=11.0$, $\epsilon_{\mathrm{l}}=6.0$, $\rho=0.60$, and $t=1.2\Lambda$.}
\end{figure}

The single-layer RML used to revive the Friedrich--Wintgen BICs in this study has the same configuration as the parity-restoring layer (PRL) employed in a previous study to recover accidental BICs in vertically asymmetric lattices \cite{SGLee2026Recovery}. The two layers, however, act through different mechanisms. In the previous study, the accidental BICs arise from a single guided mode, either $\mathrm{TE}_{0}$ or $\mathrm{TE}_{1}$, and the PRL restores the parity of the radiation source of the guided mode, so that the radiation into the cover and the substrate can vanish simultaneously at a specific wave vector. In the present study, the Friedrich--Wintgen BICs involve two guided modes, $\mathrm{TE}_{0}$ and $\mathrm{TE}_{2}$, and the waves radiated by the two modes can cancel each other in both the cover and the substrate when $\kappa_{0}=\kappa_{2}$. The radiation-source parity of the individual guided modes therefore need not be restored. Figure~\ref{fig4}(a) shows the wave vectors satisfying $|\kappa_{0}/\kappa_{2}|=1$, $\arg(\kappa_{0}/\kappa_{2})=0$, and Eq.~(\ref{FWcondition}) as functions of the RML thickness $h$. As $h$ increases, the wave vectors satisfying $|\kappa_{0}/\kappa_{2}|=1$ and Eq.~(\ref{FWcondition}) decrease gradually at different rates. The wave vector satisfying $\arg(\kappa_{0}/\kappa_{2})=0$ in Fig.~\ref{fig2}(j) shifts toward larger $k_x$, while another wave vector satisfying $\arg(\kappa_{0}/\kappa_{2})=0$ appears at a finite thickness and increases with $h$. The three curves intersect at $h=h_{\mathrm{BIC}}$ and $k_x/K=0.21390$, where the Friedrich--Wintgen BICs are revived. The difference between radiation-ratio matching and parity restoration is illustrated in Fig.~\ref{fig4}(b), which shows the effective dielectric constants $\epsilon_{\mathrm{eff}}$ of the media above and below the lattice layer seen by the upper-band mode at the wave vector of $Q_{\mathrm{max}}$. In the previous study, the parity is restored when $\epsilon_{\mathrm{eff}}$ above the lattice layer becomes equal to $\epsilon_{\mathrm{s}}$. In Fig.~\ref{fig4}(b), $\epsilon_{\mathrm{eff}}$ above the lattice layer reaches $\epsilon_{\mathrm{eff}}$ below the lattice layer at $h=0.06689\Lambda$, where $Q_{\mathrm{max}}$ in Fig.~\ref{fig3}(e) remains of the order of $10^{6}$. At $h=h_{\mathrm{BIC}}$, in contrast, $\epsilon_{\mathrm{eff}}$ above the lattice layer is 2.60, larger than $\epsilon_{\mathrm{s}}=2.1316$. The Friedrich--Wintgen BICs are therefore revived at a thickness at which the parity-restoring condition is not met.

\begin{figure}[t]
\centering
\includegraphics[width=\columnwidth]{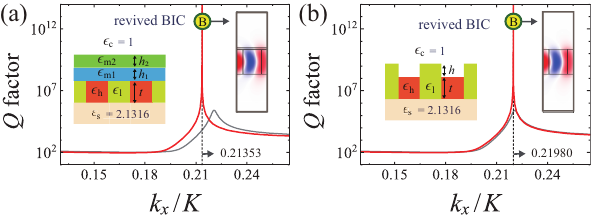}
\caption{\label{fig5} FEM-simulated radiative $Q$ factors of the upper band in the asymmetric lattice ($\epsilon_{\mathrm{c}}=1$, $\epsilon_{\mathrm{s}}=2.1316$) with (a) a two-layer RML consisting of a lower layer with $\epsilon_{\mathrm{m1}}=4.0$ and $h_{1}=0.04\Lambda$ and an upper layer with $\epsilon_{\mathrm{m2}}=3.0$ and $h_{2}=0.06417\Lambda$ and (b) a dielectric layer with a dielectric constant of 6.0 and a thickness of $h=0.02566\Lambda$ placed only on the low-index regions of the lattice layer. The gray curves show the $Q$ factors without the additional dielectric layers. The insets show the lattice structures and the $E_y$ distributions of the revived BICs. The vertical dotted lines indicate the wave vectors of the revived BICs. The yellow markers labeled B denote the revived BICs. The lattice parameters are $\epsilon_{\mathrm{h}}=11.0$, $\epsilon_{\mathrm{l}}=6.0$, $\rho=0.60$, and $t=1.2\Lambda$.}
\end{figure}

The condition $\kappa_{0}=\kappa_{2}$ concerns the waves radiated by the two guided modes and does not specify how the two radiation ratios are tuned. Radiation-ratio matching is therefore not restricted to the single-layer RML. As discussed above, the mismatch between $\kappa_{0}$ and $\kappa_{2}$ in the asymmetric lattice results from the shift of the electric fields toward the substrate, and the RML compensates for the shift by modifying the dielectric distribution along the vertical direction. Other modifications of the vertical dielectric distribution may also be used to achieve radiation-ratio matching. For example, when $\epsilon_{\mathrm{h}}$ increases linearly from 10.8156 at the bottom of the lattice layer to 11.1844 at the top while $\epsilon_{\mathrm{l}}$ is kept at 6.0, FEM simulations show that the BICs are revived at $k_x/K=0.22005$. Likewise, the RML need not be a single layer and may consist of multiple uniform layers with different dielectric constants. Figure~\ref{fig5}(a) shows the $Q$ factor of the upper band in the asymmetric lattice in Figs.~\ref{fig2}(f)--\ref{fig2}(j) with a two-layer RML, which consists of a lower layer with $\epsilon_{\mathrm{m1}}=4.0$ and $h_{1}=0.04\Lambda$ and an upper layer with $\epsilon_{\mathrm{m2}}=3.0$ and $h_{2}=0.06417\Lambda$. The $Q$ factor diverges at $k_x/K=0.21353$, whereas the $Q$ factor without the RML, shown by the gray curve, has a finite maximum of $2.6\times10^{5}$. Furthermore, the additional dielectric layer need not be uniform along the $x$ direction. In Fig.~\ref{fig5}(b), a layer with a dielectric constant of 6.0 is placed only on the low-index regions of the lattice layer, and the $Q$ factor diverges at $k_x/K=0.21980$ for a layer thickness of $h=0.02566\Lambda$. The required thickness is smaller than that of the uniform RML with the same dielectric constant, $h_{\mathrm{BIC}}=0.04414\Lambda$. The insets of Figs.~\ref{fig5}(a) and \ref{fig5}(b) show that the electric fields of the upper-band modes at the two wave vectors are well confined to the lattice layer and the additional layers, indicating that the Friedrich--Wintgen BICs are revived. The spatial distribution of the radiation source of each guided mode is determined by the electric field distribution of the mode and the periodic modulation of the dielectric constant. Because the average dielectric constant influences the electric field distributions of the guided modes, $\kappa_{0}$ and $\kappa_{2}$ depend on the vertical distributions of both the average dielectric constant and the modulation. Among these approaches, the single-layer RML is the simplest because the lattice layer itself remains unchanged and only the layer thickness needs to be adjusted for a given dielectric constant.

\begin{figure}[t]
\centering
\includegraphics[width=\columnwidth]{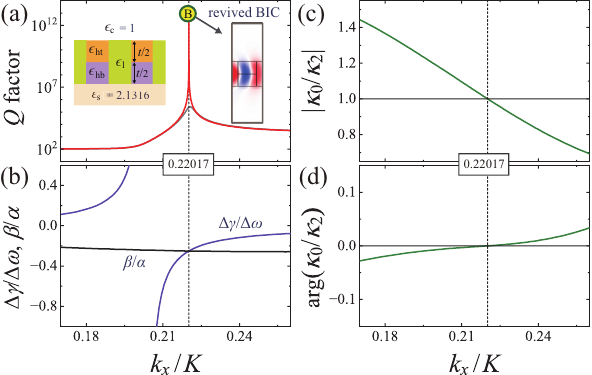}
\caption{\label{fig6} FEM-simulated (a) radiative $Q$ factors of the upper band, (b) two sides of Eq.~(\ref{FWcondition}), and (c) magnitude ratio and (d) phase difference of the radiation ratios $\kappa_{0}$ and $\kappa_{2}$ in the asymmetric lattice ($\epsilon_{\mathrm{c}}=1$, $\epsilon_{\mathrm{s}}=2.1316$) with odd-parity compensation ($\epsilon_{\mathrm{ht}}=11.047$, $\epsilon_{\mathrm{hb}}=10.953$). The insets in (a) show the lattice structure and the $E_y$ distribution of the revived BIC. The vertical dotted lines in (a)--(d) indicate the wave vector at which Eq.~(\ref{FWcondition}) is satisfied. The phase difference $\arg(\kappa_{0}/\kappa_{2})$ in (d) is given in units of $\pi$. The yellow marker labeled B in (a) denotes the revived BIC. The lattice parameters are $\epsilon_{\mathrm{l}}=6.0$, $\rho=0.60$, and $t=1.2\Lambda$.}
\end{figure}

We next show that radiation-ratio matching also explains the recovery of tunable BICs by odd-parity compensation reported recently \cite{Huang2026}. In that previous study, odd-parity compensation was used to recover Friedrich--Wintgen BICs formed by two coupled guided resonances in a photonic crystal slab on a substrate. The odd-parity perturbation introduced by the substrate was compensated by a second odd-parity perturbation, implemented in the simplest case by dividing the slab into top and bottom layers with higher and lower dielectric constants, respectively. The dielectric constants required for BIC recovery were determined numerically. To examine this recovery in terms of the radiation ratios, we apply the same scheme to the asymmetric lattice in Figs.~\ref{fig2}(f)--\ref{fig2}(j). As illustrated in the inset of Fig.~\ref{fig6}(a), the high-index part of the lattice layer is divided into top and bottom halves with dielectric constants $\epsilon_{\mathrm{ht}}$ and $\epsilon_{\mathrm{hb}}$, respectively. The values of $\epsilon_{\mathrm{ht}}$ and $\epsilon_{\mathrm{hb}}$ were varied by equal amounts in opposite directions from $\epsilon_{\mathrm{h}}=11.0$ and optimized by the same numerical method \cite{Huang2026}. Figure~\ref{fig6}(a) shows that the $Q$ factor of the upper band diverges at $k_x/K=0.22017$ for the optimized values of $\epsilon_{\mathrm{ht}}=11.047$ and $\epsilon_{\mathrm{hb}}=10.953$, whereas the $Q$ factor for $\epsilon_{\mathrm{ht}}=\epsilon_{\mathrm{hb}}=11.0$, shown by the gray curve, has a finite maximum of $2.6\times10^{5}$. The inset of Fig.~\ref{fig6}(a) shows that the electric field of the upper-band mode at this wave vector is well confined to the lattice layer. Equation~(\ref{FWcondition}) is satisfied at $k_x/K=0.22017$, where $\Delta\gamma/\Delta\omega$ and $\beta/\alpha$ intersect in Fig.~\ref{fig6}(b). At the same wave vector, the magnitude ratio in Fig.~\ref{fig6}(c) is unity and the phase difference in Fig.~\ref{fig6}(d) is zero. The results in Fig.~\ref{fig6} demonstrate that the odd-parity compensation introduced in the previous study is equivalent to radiation-ratio matching.

\begin{figure}[t!]
\centering
\includegraphics[width=\columnwidth]{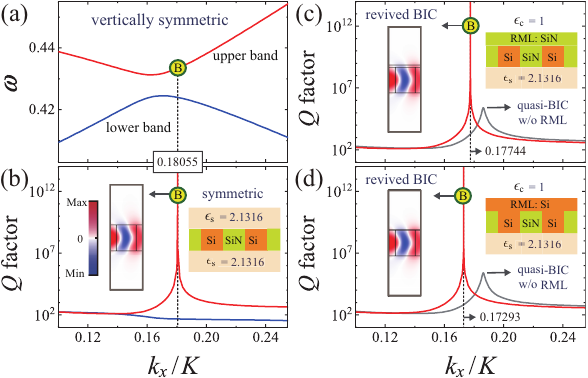}
\caption{\label{fig7} FEM-simulated (a) dispersion relations and (b) radiative $Q$ factors near the avoided crossing of the $\mathrm{TE}_{0}$ and $\mathrm{TE}_{2}$ modes in the vertically symmetric Si/SiN lattice. Radiative $Q$ factors of the upper band in the asymmetric lattice with (c) a SiN RML of $h=0.10244\Lambda$ and (d) a Si RML of $h=0.03076\Lambda$. The yellow markers labeled B denote the BICs. The insets in (b)--(d) show the $E_y$ distributions of the BICs. The lattice parameters are $\epsilon_{\mathrm{h}}=12.1104$, $\epsilon_{\mathrm{l}}=4.00$, $\rho=0.60$, and $t=1.2\Lambda$.}
\end{figure}

Finally, we show that the Friedrich--Wintgen BICs can be revived by RMLs in a lattice composed of practical materials. Figure~\ref{fig7} shows the FEM-simulated results for a Si/SiN lattice ($\epsilon_{\mathrm{h}}=12.1104$ for Si and $\epsilon_{\mathrm{l}}=4.00$ for SiN) on a SiO$_2$ substrate with $\rho=0.60$ and $t=1.2\Lambda$. In the symmetric lattice with $\epsilon_{\mathrm{c}}=\epsilon_{\mathrm{s}}$, the $\mathrm{TE}_{0}$ and $\mathrm{TE}_{2}$ modes form an avoided crossing, as shown in Fig.~\ref{fig7}(a). Figure~\ref{fig7}(b) shows that the $Q$ factor of the upper band diverges at $k_x/K=0.18055$, whereas the lower band remains leaky with $Q\approx 47$ at the same wave vector. As shown in the inset of Fig.~\ref{fig7}(b), the electric field of the upper-band mode at this wave vector is well confined to the lattice layer. When the cover is replaced with air, the BICs turn into quasi-BICs, and the $Q$ factor of the upper band has a finite maximum of $2.5\times10^{5}$ at $k_x/K=0.18621$, as shown by the gray curves in Figs.~\ref{fig7}(c) and \ref{fig7}(d). With a SiN RML ($\epsilon_{\mathrm{m}}=4.00$) of thickness $h_{\mathrm{BIC}}=0.10244\Lambda$, the $Q$ factor of the upper band diverges at $k_x/K=0.17744$, as shown in Fig.~\ref{fig7}(c). With a Si RML ($\epsilon_{\mathrm{m}}=12.1104$) of thickness $h_{\mathrm{BIC}}=0.03076\Lambda$, the $Q$ factor diverges at $k_x/K=0.17293$, as shown in Fig.~\ref{fig7}(d). The insets of Figs.~\ref{fig7}(c) and \ref{fig7}(d) show that the electric fields of the upper-band modes at the two wave vectors are well confined to the lattice layer and the RML, indicating that the Friedrich--Wintgen BICs are revived. The smaller $h_{\mathrm{BIC}}$ for the Si RML is consistent with the dependence of $h_{\mathrm{BIC}}$ on $\epsilon_{\mathrm{m}}$ in Fig.~\ref{fig3}(f).

\section{Conclusion}

In conclusion, we have shown that Friedrich--Wintgen BICs can be revived in vertically asymmetric photonic lattices by radiation-ratio matching. Our temporal coupled-mode analysis of the avoided crossing between the $\mathrm{TE}_{0}$ and $\mathrm{TE}_{2}$ guided modes shows that the Friedrich--Wintgen BICs form when two conditions are satisfied at the same wave vector. The redistribution of the radiation loss between the two hybrid modes must be maximized, and the radiation ratios of the two guided modes must be equal. In vertically symmetric lattices, the two radiation ratios are equal at every wave vector, and the BICs form where the redistribution is maximized. In vertically asymmetric lattices, the two radiation ratios generally differ from each other, and the BICs are replaced by quasi-BICs whose $Q$ factors scale as the inverse square of the mismatch between the radiation ratios. We introduced an RML, a uniform dielectric layer placed between the lattice layer and the air cover, and showed that the two radiation ratios become equal at a specific RML thickness, where the BICs are revived despite the absence of vertical mirror symmetry. FEM simulations confirmed the analytical results and showed that the BICs are revived for RML dielectric constants ranging from 2.2 to 12. Radiation-ratio matching is not restricted to the single-layer RML and can be achieved by various modifications of the vertical dielectric distribution. We have also verified that the odd-parity compensation introduced in a previous study is equivalent to radiation-ratio matching. The revival of the BICs was further demonstrated in Si/SiN lattices on a SiO$_2$ substrate with SiN and Si RMLs. Our results clarify why Friedrich--Wintgen BICs disappear under vertical asymmetry and identify radiation-ratio matching as an effective design strategy for realizing the BICs in substrate-supported photonic lattices.

\begin{acknowledgments}
This research was supported by a grant from the National Research Foundation of Korea, funded by the Ministry of Science and ICT (No. 2022R1A2C1011091).
\end{acknowledgments}

\section*{Data Availability}
Data underlying the results in this paper may be obtained from the authors upon reasonable request.

\end{document}